\documentclass[a4paper,10pt,twocolumn]{article}
\usepackage[T1]{fontenc}
\usepackage{amsmath,amssymb,amsthm}
\usepackage{stix}
\usepackage{inconsolata}
\usepackage{microtype}
\usepackage[a4paper,hmargin=27mm,top=27mm,bottom=28mm,
            noheadfoot,columnsep=17pt]{geometry}
\usepackage{graphicx,booktabs,tabularx}
\usepackage{float,needspace}
\usepackage{caption}
\usepackage{titlesec}
\usepackage[numbers,sort&compress]{natbib}
\usepackage{xurl}
\usepackage[hidelinks]{hyperref}
\titleformat{\section}{\large\bfseries\raggedright}{\thesection.}{.5em}{}
\titleformat{\subsection}{\fontsize{11pt}{13pt}\selectfont\bfseries\raggedright}
  {\thesubsection.}{.5em}{}
\titlespacing*{\section}{0pt}{12pt plus 2pt minus 2pt}{5pt}
\titlespacing*{\subsection}{0pt}{8pt plus 2pt minus 1pt}{3pt}
\titlespacing*{\paragraph}{0pt}{6pt plus 1pt minus 1pt}{.5em}
\newtheorem{proposition}{Proposition}
\newcommand{\papertitle}{How Local Proposal Policies Affect Block Admission, Throughput, and Replica Agreement in a Simulated Ledger}
\newcommand{\keywordsfirst}{Blockchain simulation, Block proposal, Multi-agent reinforcement learning}
\newcommand{\keywordslast}{Transaction throughput, Replica consistency}
\newcommand{\paperkeywords}{\keywordsfirst, \keywordslast}
\title{\papertitle}
\author{Chen Song \and Jing Li \and Tao Xie}
\date{}
\hypersetup{
  pdftitle={\papertitle},
  pdfauthor={Chen Song, Jing Li, Tao Xie},
  pdfsubject={Local proposal policies in a simulated replicated ledger},
  pdfkeywords={\paperkeywords}
}
\renewenvironment{abstract}{%
  \par{\centering\fontsize{11pt}{13pt}\selectfont\bfseries Abstract\par}%
  \vspace{5pt}\noindent\ignorespaces}
  {\par\medskip\noindent\textbf{Keywords.}\enspace
   \keywordsfirst,\\\keywordslast\par}

\begin{document}
\setlength{\abovedisplayskip}{8pt plus 2pt minus 2pt}
\setlength{\belowdisplayskip}{8pt plus 2pt minus 2pt}
\twocolumn[{
  \begin{center}
    \parbox{.86\textwidth}{\centering\fontsize{14pt}{17pt}\selectfont\bfseries\papertitle}\par
    \vspace{12pt}
    {\fontsize{11pt}{13pt}\selectfont\bfseries Chen Song\qquad Jing Li\qquad Tao Xie\textsuperscript{*}\par}
    \vspace{5pt}
    National University of Defense Technology, Changsha 410073, China\par
    \href{mailto:songchen_25@nudt.edu.cn}{\nolinkurl{songchen_25@nudt.edu.cn}}\quad
    \href{mailto:lijing18@nudt.edu.cn}{\nolinkurl{lijing18@nudt.edu.cn}}\quad
    \href{mailto:hamishxie@vip.sina.com}{\nolinkurl{hamishxie@vip.sina.com}}\par
    \textsuperscript{*}Corresponding author
  \end{center}
  \vspace{9pt}
\noindent\makebox[\textwidth][c]{%
\begin{minipage}{.92\textwidth}
\begin{abstract}
A ledger can append blocks more often and still process fewer transactions per round. We study this trade-off in a simulated ledger where nodes choose actions from local observations, a shared admission procedure appends at most one block per round, and replicas can miss broadcasts of the canonical chain. Across ten matched seeds at each of two population sizes, both learned proposal policies increased block admission relative to a fixed local rule selected from six candidates on separate development seeds. At 20 nodes, independent proximal policy optimization (IPPO) raised the admission rate from 44.60\% to 51.24\%. Its blocks held 4.42 transaction entries on average, compared with 6.62 under the rule, so throughput fell from 2.950 to 2.267 entries per round. Replica tips differed from the canonical tip in 20.9\% of node-rounds under IPPO and 9.3\% under the rule. Multi-agent PPO with a centralized critic (MAPPO) showed the same trade-off at 20 nodes. At 5 nodes, MAPPO increased both admission and throughput, although tip disagreement still rose. In a separate 20-node experiment, broadcast reception fell from 0.95 to 0.50 with the mechanism controller disabled. For both learners, continuing training from the pre-change checkpoint yielded no detectable admission gain over freezing the policy in the final five of 15 post-change episodes.
\end{abstract}
\end{minipage}}\par
  \vspace{16pt}
}]

\section{Introduction}
\label{sec:introduction}

An admitted block advances the canonical chain by one block whether it carries one transaction entry or ten. Throughput depends on both how often the chain advances and how many entries its blocks contain. A third outcome matters to a node reading its local replica. Even after a block enters the canonical chain, the node may end the round with a different block at its tip. We ask how these three measures rank proposal policies that nodes can execute using local information.

Consensus protocols specify how participants reach agreement under assumptions about timing and faults \cite{nakamoto_bitcoin_nodate,castro1999pbft,yin2019hotstuff,bano2019sok}. We study the choice of proposal policy within a common admission procedure. Each node chooses among proposal, validation, and waiting using its local pool size and a measure of its replica length. The simulation environment selects a proposer, checks the candidate against the canonical ledger, and broadcasts the resulting chain. A node can miss the broadcast or extend its own replica locally. End-of-round tip disagreement measures the outcome of these operations against a single canonical chain. The environment performs canonical admission as a shared operation, without a vote among replicas.

Learning from local observations has been used in network control and resource allocation \cite{mao_neural_2017,naderializadeh_resource_2021,mao_learning_2019}. Some nodes may learn to propose more often than others. A fixed priority rule can also assign this role, which makes it a stronger comparator than a rule that treats every node identically. We compare independent proximal policy optimization (IPPO) with multi-agent PPO trained with a centralized critic (MAPPO). Both execute locally, although centralized training gives the critic information from other nodes \cite{tan_multi-agent_1993,lowe_multi-agent_2017,zhang_multi-agent_2021}. We screen six local rules on separate development seeds. The selected rule assigns one node priority before execution and uses local pool availability to decide when to propose. We evaluate a scheduler with access to all nodes' eligibility and inactivity separately.

Under stationary reception, we compare policies in 5- and 20-node systems using ten matched evaluation seeds for each size. At 20 nodes, IPPO and MAPPO exceed the priority rule's admission rate by 6.64 and 9.16 percentage points, respectively. The priority rule nevertheless records more transaction entries per round than either learner. Admitted blocks under the rule hold 6.62 entries on average, compared with 4.42 for IPPO and 5.20 for MAPPO. These occupancies yield 2.950, 2.267, and 2.795 entries per round for the rule, IPPO, and MAPPO, respectively. Under the rule, local tips also agree with the canonical tip more often. At 5 nodes, MAPPO's gain in admission is large enough to lift throughput above the rule's, from 0.963 to 1.136 entries per round. Its tips still disagree more often, even as average divergence measured over the full chains falls.

A change in broadcast reception poses a different question. A policy with frozen weights can respond to changes in its local pool and replica, so performance after a shift alone cannot identify what further training contributes. At 20 nodes, we resume each learner from the same checkpoint in four conditions. We either continue training or freeze its weights, with broadcast reception held constant or reduced in each case. The mechanism controller is disabled throughout this experiment. When reception falls from 0.95 to 0.50, neither learner shows a detectable admission benefit from continued training in the final five of 15 post-change episodes. Across these episodes, every run under degraded reception falls short of the prespecified recovery criterion. Additional experiments examine workload, scale, fairness, and action overrides.

\section{Related Work}
\label{sec:related}

A node's decision to propose a block depends on what it can observe, how the ledger selects a proposer, and how the node is rewarded. These choices also determine which policies can be compared on equal terms.

\subsection{Consensus and strategic participation}

Nakamoto consensus coordinates permissionless participants through proof of work and longest-chain selection \cite{nakamoto_bitcoin_nodate}. Later systems improve throughput or confirmation through leader/transaction separation, graph ledgers, or sharding \cite{eyal_bitcoin-ng_2016,bagaria_prism_2019,li_decentralized_nodate,luu_secure_2016,kokoris-kogias_omniledger_2017,li_oric-shard_2026}. Committee protocols such as PBFT and HotStuff instead provide deterministic guarantees under explicit membership, timing, and fault assumptions \cite{castro1999pbft,yin2019hotstuff}. Recent surveys emphasize that consensus choices continue to involve coupled trade-offs among participation, efficiency, decentralization, and security \cite{hussein_evolution_2023}.

Selfish mining demonstrates that protocol-compliant behavior need not be a dominant strategy in proof-of-work systems \cite{eyal_majority_2018}, while proof-of-stake designs study rewards and security under carefully specified rational and cryptographic models \cite{saleh_blockchain_nodate,kiayias_ouroboros_2016}. Here we compare the immediate rewards available to a proposer, validator, or waiting node under the same selection outcome.

Lapin and Mazumdar evaluate a participation incentive model in simulation as a complement to a voting-based permissioned ledger \cite{lapin_permissioned_2025}. We also study decisions surrounding a ledger rule. Our experiment fixes the admission procedure and measures how changing the local proposal policy affects block frequency, block occupancy and the states of replicas.

\subsection{Learning and adaptive control in networked systems}

Pensieve learns adaptive bitrate decisions from delivery observations, Decima learns workload-aware cluster scheduling, and decentralized wireless agents learn resource allocation from local information \cite{mao_neural_2017,mao_learning_2019,naderializadeh_resource_2021}. Delayed and missing observations change the learning problem and the policy value a controller can attain \cite{chen_impaired_2023}. We vary reception while keeping the information available to each actor fixed in form.

Related blockchain work has used reinforcement learning to tune system parameters or application-level decisions. Examples include joint energy-trading and consensus selection, explainable parameter adjustment for consortium chains, and dynamic transaction handling for time-critical permissioned blockchains \cite{wang_joint_2023,zhai_explainable_2024,zhang_pbrl_2024}. In our setting the nodes themselves decide whether to propose, validate, or wait.

\subsection{MARL and CTDE under distributed information}

Independent learning treats other learners as part of a changing environment \cite{tan_multi-agent_1993}. Centralized training with decentralized execution (CTDE) supplies broader information during training while preserving local execution \cite{lowe_multi-agent_2017}. MAPPO uses this approach for cooperative learning \cite{yu_surprising_2022}. Other approaches include heterogeneous-agent update schemes, decentralized natural policy gradients over communication graphs, and explicit reconstruction of information hidden by partial observability \cite{zhong_harl_2024,chen_decentralized_npg_2024,kang_ma2e_2025}.

BenchMARL provides a standardized framework spanning independent and centralized-training algorithms \cite{bettini_benchmarl_2024}, while broader empirical guidance stresses matched conditions, uncertainty reporting, and transparent baselines \cite{patterson_empirical_2024}. Our evaluation therefore compares IPPO and a controlled CTDE MAPPO implementation with matched seeds and distinguishes a decentralized information-matched rule from a globally coordinated reference. Both learners use clipped PPO updates in an environment where other nodes' policies can also change \cite{schulman_proximal_2017,zhang_multi-agent_2021}.

\subsection{Learning-assisted consensus and positioning}

LearnChain uses a permissioned blockchain to make CTDE model updates transparent and auditable \cite{sami_learnchain_2024}. Here nodes learn when to propose blocks in the ledger itself. Existing blockchain benchmarks emphasize implementation-level throughput, latency, and resource costs \cite{dinh2017blockbench}. We measure how local policies affect block production, replica consistency and stale work as reception varies.

We compare decentralized actors with local rules that can use backlog or fixed roles, and treat the globally coordinated scheduler as a separate reference. By measuring both block occupancy and admission on the same rounds we can identify why policies rank differently on block frequency and entry throughput. A same-checkpoint comparison tests whether continued updates account for performance after a reception change.

\section{System Model}
\label{sec:system}

Each node maintains a local replica and transaction pool. The simulator also maintains a canonical sequence against which it checks candidate blocks and measures each replica. Throughout, a \emph{finalized} block is one that the environment has appended to this sequence.

\subsection{Partially observed hybrid interaction}

\begin{figure}[!tbp]
    \centering
    \includegraphics[width=\columnwidth]{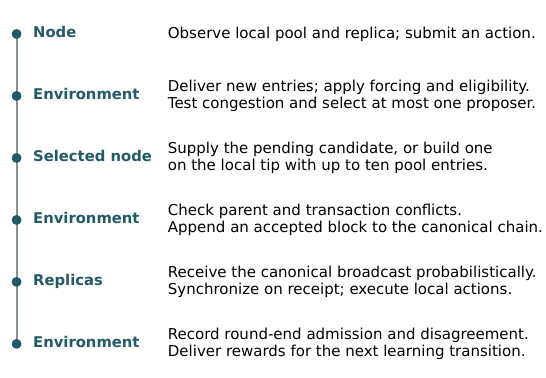}
    \caption{Execution order of one ledger round. The action is sampled before new transactions arrive. Canonical admission precedes broadcast. Local execution of the previously chosen actions follows broadcast.}
    \label{fig:consensus_loop}
\end{figure}

At the start of a round, each node chooses an action using its current local observation. Figure~\ref{fig:consensus_loop} follows that action through admission and the subsequent replica update.

We model the interaction as a partially observed hybrid stochastic game with a finite action set. At round $t$, the environment has full state $x_t\in\mathcal{X}$. It includes the canonical finalized chain, all local replicas, transaction pools, the finalized transaction-conflict registry, reward/proposal/inactivity histories, forced-proposer and proposer-selection state, the current threshold and mechanism parameters, network reception state, episode/regime state, and attack state where applicable. Chains, actions, and counters are discrete, while network, reward, and policy variables may be real-valued.

Agent $i$ observes
\begin{equation}
 o_{i,t}=[q_{i,t},b_{i,t},h_{i,t}],
 \enspace b_{i,t}=\begin{cases}100,& |L_{i,t}|=0,\\10|L_{i,t}|,& |L_{i,t}|>0.\end{cases}
 \label{eq:observation}
\end{equation}
where $q_{i,t}$ counts local transaction entries, $L_{i,t}$ is the local replica and $b_{i,t}$ is a chain-length proxy with a special value for an empty chain. The neighbor list is unpopulated in these experiments, so $h_{i,t}=0.5$ throughout. The runtime actor can respond to changes in its pool and replica, but has no direct reception-probability or measured network-health input. Agent $i$ samples $a_{i,t}$ from $\pi_i(\cdot\mid o_{i,t})$ over
\begin{equation}
    \mathcal{A}_i=\{\textsc{Propose},\textsc{Validate},\textsc{Wait}\}.
\end{equation}
Let $\mathbf a_t=(a_{1,t},\ldots,a_{n,t})$ denote the joint action. The transition law maps $(x_t,\mathbf a_t)$ and the exogenous draws to a new state and per-node rewards. Only the training critic of MAPPO receives the concatenated observations.

\subsection{Round semantics and replica state}

The environment records the initial chains at $T0$, generates transactions and delivers each new entry independently to each node with probability 0.8. Selection uses the resulting pool eligibility and the actions already submitted. If it selects a node, the environment checks that node's pending candidate, asking the node to build one from its local tip if necessary. Building a block takes up to ten entries from the front of the local pool, extends the local replica and caches the candidate. The environment can append at most one block under the checks in Section~\ref{sec:validation}.

The environment then offers the current canonical chain to the nodes. On receipt, a node with an empty replica copies the chain. A node with a different tip replaces its replica after checking canonical continuity. A node that misses the broadcast retains its local chain. $T1$ measures the chains after this step. The nodes now execute their previously chosen actions, including any forced proposals. A local proposal can leave a speculative block pending for later selection. \emph{Validate} identifies a reward category and is recorded in block metadata when applicable. It sends no vote and the environment counts no quorum for admission. \emph{Wait} performs no local ledger operation. The environment records $T2$ after local execution and $T3$ at the end of the round. A strict canonical prefix is a lagging replica, a mismatch at a shared height is a content conflict, and a replica extending a matching chain beyond the canonical tip is speculative. Consistency measures use $T3$ unless indicated otherwise.

The default canonical reception probability is $p_{\mathrm{recv}}=0.95$. Additional profiles use seed-fixed per-node probabilities from $\{0.95,0.90,0.80,0.70,0.60\}$ and scheduled changes in reception. These parameters govern receipt of the canonical broadcast independently of transaction delivery.

\section{Ledger Admission and Rewards}
\label{sec:mechanism}

The environment assigns a reward branch when it processes the submitted actions. Admission of the selected candidate is a subsequent decision. Selection can therefore earn a proposer reward even when its candidate fails the ledger checks.

\subsection{Role-aware structured incentives}
\label{sec:rewards}

Let $R_t>0$ be the current base reward, $P_t>0$ the base penalty, and $\delta_t$ the proposer-reward decay factor. In a successful mechanism branch with selected proposer $p$, the structured reward is
\begin{equation}
\renewcommand{\quad}{\enspace}
r_{i,t}=\begin{cases}
\delta_tR_t, & i=p,\\
0.4R_t, & i\text{ is an unselected voluntary proposer},\\
0.2R_t, & i\text{ is an unselected forced proposer},\\
0.6R_t, & i\text{ validates},\\
0.1R_t, & i\text{ waits}.
\end{cases}
\label{eq:success-rewards}
\end{equation}
In the binary comparison every agent instead receives one if a block enters the canonical ledger that round and zero otherwise. Both schemes retain the same mechanism-level reward histories for proposer selection. The learner rewards differ in scale, how credit is distributed, and whether payment depends on selection or admission. With no eligible candidates, every agent receives the common structured fallback of $0.1$ times the configured base reward. After successful selection the structured rewards stand even if the candidate is rejected, while the binary reward is zero.

The default proposer-history weight is
\begin{equation}
 w_i=\max\left(0.1,\frac{H_i}{100}\right),
\end{equation}
where $H_i$ is cumulative mechanism reward. Selection multiplies this weight by the inactivity factor $\min(2,I_i/5)$ and by two for forced candidates. The environment normalizes over eligible candidates and samples uniformly if all weights are zero. Section~\ref{sec:rq4} examines alternative history weights.

\subsection{Congestion control}

The mechanism uses integer threshold
\begin{equation}
 \tau(n,\alpha)=\max\{2,\lfloor\alpha n\rfloor\},
 \enspace \alpha=1/3\text{ by default}.
\end{equation}
If the number of eligible voluntary proposers reaches $\tau$, the environment selects no proposer. Eligible voluntary proposers receive $-1.2P_t$. Eligible forced candidates, validators and waiters receive 0.3, 0.7 and 0.1 times the configured base reward, respectively. An ineligible proposer omitted from the reward map receives zero in the selection and congestion branches.

\subsection{Forced proposal}
\label{sec:forced}

An inactivity counter can designate a node as a forced proposal candidate. The environment excludes candidates with empty pools. A selected node still faces the canonical checks and may submit a block with a stale parent. Section~\ref{sec:rq4} measures the resulting changes in admission, throughput, and stale work.

\subsection{Eligibility-aware proposer selection}
\label{sec:eligibility}

Eligibility-aware proposer selection defines the voluntary candidate set as
\begin{equation}
 \mathcal{P}_t=\{i\notin\mathcal F_t:a_{i,t}=\textsc{Propose}\ \wedge\
                 \mathcal{T}_{i,t}\neq\varnothing\},
\end{equation}
where $\mathcal F_t$ contains nodes designated as forced candidates and $\mathcal{T}_{i,t}$ is the local pool after transaction delivery. The environment draws from eligible voluntary and forced candidates when the congestion test permits selection. The parent check follows selection.

The globally coordinated reference heuristic B1 centrally scans all nodes' pool eligibility and inactivity histories, chooses exactly one eligible node by maximum inactivity with node identifier as a deterministic tie-breaker, and writes the complete joint-action profile. All remaining nodes validate. If no node has transactions, all nodes wait. This fixed scheduler supplies a reference with global information and control of the joint action.

The information-matched H\_local-rand heuristic makes an independent decision at each node from its own $q_i$ and the static protocol constant $n$:
\begin{equation}
 a_i=\begin{cases}
 \textsc{Validate}, & q_i=0,\\
 \textsc{Propose}\text{ with probability }1/n, & q_i>0,\\
 \textsc{Validate}\text{ otherwise}, & q_i>0.
 \end{cases}
 \label{eq:h-local}
\end{equation}
Each node samples from this rule using a random seed derived separately from the environment seed. The same forcing rule applies to H\_local-rand and to learned actions.

\subsection{Canonical-chain and transaction-conflict validation}
\label{sec:validation}

Each candidate records the tip of the node's replica when the block is built. The environment checks the required fields and its parent before canonical append. For a nonempty canonical chain it requires
\begin{equation}
 \texttt{candidate.previous\_hash}
 =H(\texttt{canonical[-1]}).
 \label{eq:parent-gate}
\end{equation}
The empty chain uses the genesis parent marker. A stale candidate is rejected with its original parent intact. Every admitted block therefore satisfies
\begin{equation}
 \forall k>0:\quad B_k.\texttt{previous\_hash}=H(B_{k-1}).
 \label{eq:continuity}
\end{equation}

The environment maps each source identifier and nonce to a payload signature. It rejects a different payload for a key already present in the candidate or canonical registry. Identical payloads can recur, so transaction throughput below counts entries included in blocks, including repeated entries.

We count a round as a mechanism success when a proposer is selected and as a finalization success when a block enters the canonical chain. A selected candidate can fail either the parent or transaction check.

\subsection{Mechanism properties and local incentive structure}
\label{sec:properties}

The controller configuration bounds $R_t\in[15,200]$, $P_t\in[0.5,3]$, and $\delta_t\in[0.6,0.9]$. The propositions below compare the rewards for individual actions within a single round.

\begin{proposition}[Bounded one-step reward]
Under the configured parameter bounds, every structured consensus reward satisfies $-3.6\leq r_{i,t}\leq180$.
\end{proposition}
\begin{proof}
The minimum is the congestion penalty $-1.2P_t\geq-1.2(3)=-3.6$. In the successful branch the largest possible reward is the selected-proposer reward $\delta_tR_t\leq0.9(200)=180$; every other multiplier in either branch is at most $0.7$.
\end{proof}

\begin{proposition}[Validation preference within a fixed branch]
If $R_t>0$, a validator receives more than a waiting agent in either a successful branch or a congestion branch.
\end{proposition}
\begin{proof}
After selection the rewards satisfy $0.6R_t>0.1R_t$. In congestion the corresponding inequality is $0.7R_0>0.1R_0$, where $R_0>0$ is the configured base reward. In the no-candidate branch all agents receive the same fallback reward.
\end{proof}

\begin{proposition}[Selected-proposer ordering]
In a successful branch, if the candidate is valid, $R_t>0$, and $\delta_t>0.4$, the selected proposer receives more than an unselected voluntary proposer.
\end{proposition}
\begin{proof}
The respective rewards are $\delta_tR_t$ and $0.4R_t$ in Equation~\eqref{eq:success-rewards}; the result follows directly. The configured $\delta_t\in[0.6,0.9]$ satisfies the condition.
\end{proof}

\begin{proposition}[Congestion penalty]
In the congestion branch, every eligible voluntary proposer receives a strictly negative reward when $P_t>0$, while validators and waiting agents receive positive rewards when $R_t>0$.
\end{proposition}
\begin{proof}
The branch assigns $-1.2P_t<0$, $0.7R_0>0$, and $0.1R_0>0$, respectively.
\end{proof}

The model combines partial observations with discrete chains and real-valued state variables. Standard existence results for fully observed, finite-state discounted games require different assumptions.

\section{Learning Methods}
\label{sec:learning}

IPPO trains an independent actor and critic for each node. MAPPO gives a centralized critic access to all node observations during training. Both methods use the same local information at execution.

\subsection{Independent PPO}

Each IPPO agent has a two-hidden-layer multilayer perceptron with 256 ReLU units per layer for its actor and an independent value network of the same hidden size. The actor maps the local three-feature observation to a categorical distribution over the three actions. Training uses clipped PPO with learning rate $10^{-3}$, discount $0.99$, clip width $0.2$, batch size 32, four update epochs, normalized one-step advantages, and gradient-norm clipping at 0.5 \cite{schulman_proximal_2017}. Each agent learns from its own local observation/action sequence and reward.

\subsection{CTDE MAPPO baseline}

The MAPPO baseline preserves the same decentralized actors and execution information \cite{yu_surprising_2022}. During training only, a centralized critic receives the concatenation $(o_{1,t},\ldots,o_{n,t})$ and outputs one value estimate per agent. The critic is a two-hidden-layer, 256-unit ReLU network, matching the actor width. Actor and critic use the same interaction budget and PPO hyperparameters as IPPO. The target is the one-step TD quantity
\begin{equation}
 y_{i,t}=r_{i,t}+\gamma V_i(o_{1,t+1},\ldots,o_{n,t+1}),
\end{equation}
with terminal masking. Both learners estimate advantages from one-step returns, using common PPO settings without separate MAPPO tuning.

Section~\ref{sec:rq3} tests whether further updates at this training budget improve admission after a change in reception.

\begin{figure}[!tbp]
    \centering
    \includegraphics[width=\columnwidth]{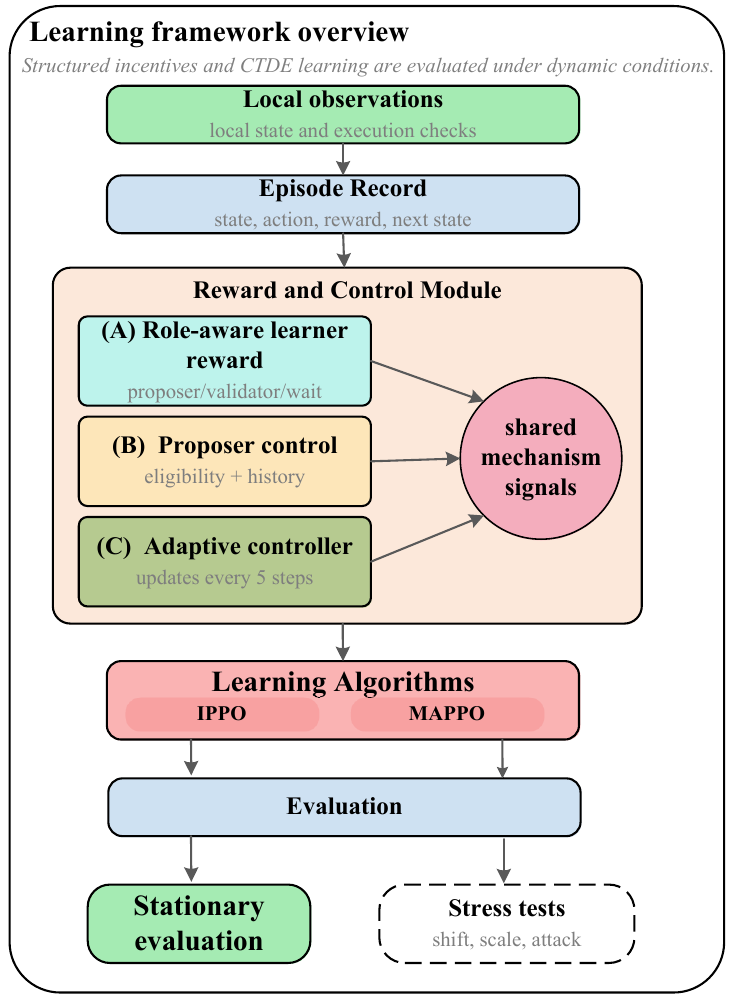}
    \caption{Policy training and ledger operation. IPPO uses each node's local transitions. MAPPO trains its critic on the joint observations, while its actors execute locally. The mechanism controller adjusts the environment parameters when enabled.}
    \label{fig:learning_framework}
\end{figure}

Figure~\ref{fig:learning_framework} shows how local transitions enter the IPPO and MAPPO updates. Both methods use role-aware learner rewards in the primary comparison. The optional controller adjusts mechanism parameters every five steps.

\section{Experimental Methodology}
\label{sec:experiments}

Two matched comparisons address proposal policy and post-change updating. The first evaluates local rules and learners under the same stationary workload. The second reuses a trained checkpoint to compare continued and frozen policies under two reception conditions. Separate experiments vary the reward, network profile, population, duration and mechanism settings.

\subsection{Research questions}

RQ1 asks how local proposal rules and learning affect block admission, block occupancy, throughput and replica agreement. RQ2 compares the complete structured and binary learner rewards. RQ3 tests post-change updating and relates the result to retention in single and repeated shifts. RQ4 examines threshold, forced-proposal and history-weight settings. RQ5 measures degradation under specified action overrides and checks conflicting transactions at the canonical admission gate.

\subsection{Metrics}
\label{sec:metrics}

Let $T$ be rounds per episode, $n$ the number of nodes, $C_t$ the canonical chain, and $L_{i,t}$ node $i$'s local chain.

\paragraph{Finalized-block success.}
\begin{equation}
 \rho_F=\frac{1}{T}\sum_{t=1}^{T}\mathbb{I}[\text{a block is finalized at }t].
\end{equation}
A round can reach proposer selection and still end without an admitted block.

\paragraph{Block occupancy and throughput.}
Let $B$ be the number of canonical blocks and $E$ their total number of transaction entries in the same $T$ rounds. Each round admits at most one block. For $B>0$, block occupancy $m$ and throughput $u$ satisfy
\begin{equation}
 m=E/B,\qquad u=E/T=(B/T)\,m=\rho_F m .
 \label{eq:occupancy}
\end{equation}
If $B=0$, throughput is zero and occupancy is undefined. For the main comparison we pool counts over equal evaluation windows before dividing, so $m$ weights each admitted block equally. Throughput counts canonical entries per simulated round. An identical transaction recorded twice contributes two entries. The earlier comparison against the symmetric rule and the secondary studies retain their original throughput statistic, the episode mean of the cumulative entries-per-round ratios measured at each round. We report those comparisons separately.

\paragraph{Replica consistency.}
For each round, normalized replica divergence is the node-mean of chain-length difference plus shared-height hash mismatches, normalized by $|C_t|$ and clipped to $[0,1]$:
\begin{equation}
\begin{split}
 \mathrm{NRD}_t=\mathrm{clip}_{[0,1]}\biggl[
 \frac{1}{n|C_t|}\sum_i\bigl(&\bigl||C_t|-|L_{i,t}|\bigr|\\
 &+M(C_t,L_{i,t})\bigr)\biggr].
\end{split}
\end{equation}
NRD is set to zero when the canonical chain is empty. Its episode value is the mean of the round values. Tip disagreement instead measures how often a node's latest block differs from the canonical tip, treating an empty chain as having an empty tip:
\begin{equation}
 D_{\mathrm{tip}}=\frac{1}{Tn}\sum_{t,i}
 \mathbb{I}[\operatorname{tip}(L_{i,t})\neq\operatorname{tip}(C_t)].
\end{equation}
A divergent branch is identified by its fork point and first divergent block hash. The fork-onset round rate is
\begin{equation}
\begin{split}
 F_{\mathrm{onset}}=\frac{1}{T}\sum_t\mathbb{I}[&\text{at least one unseen divergent}\\
 &\text{branch starts at }t].
\end{split}
\end{equation}
Several distinct branches may first appear in the same round. We also record that count separately.

\paragraph{Liveness proxy.}
For window $W=5$ and finalization indicator $F_t$,
\begin{equation}
 L_5=\frac{1}{T-W+1}\sum_{t=1}^{T-W+1}
 \mathbb{I}\left[\sum_{j=t}^{t+W-1}F_j>0\right].
 \label{eq:liveness-proxy}
\end{equation}
This measures the fraction of five-round windows that contain at least one admitted block.

\paragraph{Performance after a regime change.}
The single-shift schedules use zero-based episode indices. The change occurs at $e=15$, pre-shift performance $\bar y_{\mathrm{pre}}$ averages $e=10$--14 and late post-shift performance $\bar y_{\mathrm{post}}$ averages $e=25$--29. Retention is $\bar y_{\mathrm{post}}/\bar y_{\mathrm{pre}}$. The recovery offset marks the first of three consecutive episodes reaching $0.9\bar y_{\mathrm{pre}}$. Normalized area under the recovery shortfall is
\begin{equation}
 \mathrm{nAURC}=\frac{\sum_{e=15}^{29}\max(0,\bar y_{\mathrm{pre}}-y_e)}{15\bar y_{\mathrm{pre}}},
\end{equation}
where lower is better. Repeated-shift runs apply the same quantities separately to four 15-episode segments. Sustained-performance attainment means five consecutive episodes with $\rho_F\geq0.8$ and is reported separately from first threshold contact.

\paragraph{Fairness.}
For nonnegative per-node totals $z_i$, the Gini coefficient is
\begin{equation}
 G(z)=\frac{\sum_i\sum_j|z_i-z_j|}{2n^2\bar z}.
\end{equation}
We apply it separately to selected-proposer counts and cumulative rewards. \emph{Learner-reward Gini} uses rewards delivered to policy updates, whereas \emph{mechanism-history reward Gini} uses the history that enters proposer weighting. The two reward streams coincide in some structured-reward conditions. Top-10\% proposer share uses at least one node for small $n$.

\subsection{Configurations and statistical protocol}

Table~\ref{tab:hyperparameters} lists shared settings and study-specific treatments. In the two primary comparisons a seed is the statistical unit. We average episodes 26--30 (one-based) within each run and form differences within seed. We report pointwise 95\% percentile intervals from 20,000 paired seed resamples and use exact two-sided sign-flip tests. Holm correction is applied separately to the four stationary admission contrasts and the two learner-by-reception update interactions. Secondary measures are descriptive. Earlier studies retain their original 10,000-resample intervals and exact tests.

\begin{table*}[!tp]
\centering
\caption{Experimental configuration used for the reported comparisons.}
\label{tab:hyperparameters}
\begin{tabularx}{\textwidth}{@{}>{\raggedright\arraybackslash}p{0.20\textwidth}>{\raggedright\arraybackslash}X@{}}
\toprule
Component & Setting \\
\midrule
Core environment & $n\in\{5,20\}$; 30 episodes; 50 rounds/episode; transaction rate $\lambda=3$; $p_{\mathrm{recv}}=0.95$ \\
Mechanism & Eligibility-aware proposer selection; $\tau=\max(2,\lfloor n/3\rfloor)$ unless varied; cumulative reward-history weighting; forced proposal enabled \\
Controller & Stationary control uses the mechanism-success feedback controller. Checkpoint study fixes mechanism parameters throughout. \\
Actor observation & Pool size, local chain-length proxy (100 on an empty replica) and constant $h_i=.5$ \\
Actors & Two 256-unit ReLU layers; 3-action categorical output \\
IPPO/MAPPO & Adam $10^{-3}$; $\gamma=0.99$; clip $0.2$; batch/min-buffer 32; 4 epochs; grad clip 0.5 \\
MAPPO critic & Concatenated local observations; two 256-unit ReLU layers; one value per agent; one-step TD \\
Comparators & Six local rules screened on seeds 50--54. Formal comparisons use seeds 100--109. B1 is a separate globally coordinated reference. \\
Learning methods & B2 IPPO + binary learner reward; B3 IPPO + role-aware learner reward; B4 MAPPO + role-aware learner reward \\
Regime shifts & S1 $\lambda:3\to12$; S2 $p_{\mathrm{recv}}:.95\to.50$; S3 both; shift at episode 15 \\
Repeated shifts & $n=20$; $3\to12\to3\to12$, $.95\to.50\to.95\to.50$, or both; 10 seeds; 60 episodes \\
Checkpoint comparison & $n=20$, controller OFF. After 15 shared episodes, continue/freeze crossed with reception .95/.50 for 15 episodes. The earlier four-segment ON/OFF study uses the same initial $(R,P,I,\delta)=(25,1.5,12,.85)$. \\
Reception profiles & N0 uniform $.95$; N1 seed-fixed per-node draw from $\{.95,.90,.80,.70,.60\}$; N2 $.95\to.50\to.95$ \\
Validity checks & Scale: $n\in\{20,50,100\}$, 5 seeds, 30$\times$50; long horizon: $n=20$, 5 seeds, 200$\times$50 \\
Threshold study & $n=5$: $\tau\in\{2,3,4\}$; $n=20$: $\tau\in\{4,5,6,8\}$; 10 seeds \\
Fairness variants & Cumulative reward history; capped weighting $w_{\max}=2$; exponentially decayed history with factor $0.95$; 10 seeds \\
Attacks & $n=20$; spam, passive, validation refusal, mixed; fractions 10--50\%; 5 seeds at 10/20\%, 10 at 30/40/50\% \\
Reproducibility & Run manifests record the seed, configuration, metric definitions, and controller setting \\
\bottomrule
\end{tabularx}
\end{table*}

\section{Results}
\label{sec:results}

\subsection{RQ1: Local policies, block occupancy and replica agreement}
\label{sec:rq1}

For each population we evaluated six rules with five development seeds. When the local pool was nonempty, three rules proposed with probability $\min(1,c/n)$ for $c=1,2,3$, and one used $\min(q_i,4)/n$. Two rules assigned one or two permanent priority roles uniformly before execution. Priority nodes with entries always proposed, and other nonempty nodes proposed with probability $0.5/n$ or $1/n$, respectively. Otherwise nodes chose \emph{Validate}, subject to the common forcing rule. Selecting by mean admission in the final five development episodes chose the one-priority rule at both sizes. At runtime each node needed only its role, its own pool and the configured population.

Ten further seeds compared this rule, the original $1/n$ rule and both learners for 30 episodes of 50 rounds with reception 0.95. Methods within a seed shared transaction arrivals, delivery draws and broadcast draws. Each learner updated throughout. The same mechanism controller was enabled across methods, allowing its realized trajectory to depend on their actions.

\begin{figure*}[!tp]
\centering
\includegraphics[width=\textwidth]{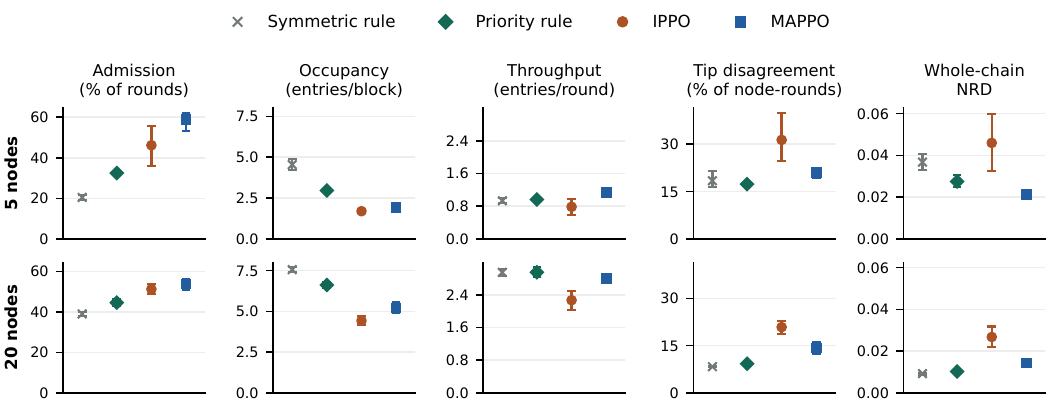}
\caption{Local policies under stationary reception. Each estimate uses the last five episodes for ten matched evaluation seeds. Occupancy divides pooled canonical entries by pooled admitted blocks. Other panels average equal-duration seed windows. Whiskers are pointwise 95\% bootstrap intervals resampling whole seeds. Tip disagreement measures the fraction of node-rounds with a different tip, while NRD measures divergence over the full replica.}
\label{fig:stationary}
\end{figure*}

At 20 nodes the priority rule admitted a block in 44.60\% of rounds, compared with 51.24\% for IPPO and 53.76\% for MAPPO (Fig.~\ref{fig:stationary}). The paired admission gains were 6.64 percentage points (95\% CI $[5.12,8.20]$) and 9.16 points ($[5.64,12.48]$). Yet the priority rule recorded 2.950 entries per round, ahead of IPPO at 2.267 and MAPPO at 2.795. Equation~\eqref{eq:occupancy} accounts for the reversal: admitted blocks held 6.62 entries under the rule, 4.42 under IPPO and 5.20 under MAPPO. The paired throughput differences were $-0.683$ entries per round for IPPO ($[-0.881,-0.482]$) and $-0.156$ for MAPPO ($[-0.293,-0.003]$). Occupancy pools entries across all admitted blocks for each policy.

The priority rule also had the lowest round-end disagreement at 20 nodes. Its tip differed from the canonical tip in 9.3\% of node-rounds, compared with 20.9\% for IPPO and 14.2\% for MAPPO. Whole-replica NRD followed the same ordering, at 0.010, 0.027 and 0.014, respectively. Canonical continuity held in every run, including rounds when local tips disagreed.

At 5 nodes admission rose from 32.48\% for the priority rule to 46.20\% for IPPO and 58.80\% for MAPPO. The paired gains were 13.72 points ($[3.44,23.24]$) and 26.32 points ($[20.40,30.04]$). All four primary admission contrasts across both sizes passed the Holm-adjusted 0.05 threshold. The smaller blocks of MAPPO at 5 nodes (1.93 entries versus 2.96 for the rule) were offset by its higher admission rate, raising throughput from 0.963 to 1.136 entries per round. Its NRD fell from 0.027 to 0.021 even as its tip disagreement rose from 17.4\% to 21.0\%. A discrepancy at the latest block need occupy only a small fraction of the chain. IPPO yielded 0.783 entries per round and 31.4\% tip disagreement at this size.

The symmetric $1/n$ rule reached 20.44\% admission at 5 nodes and 39.00\% at 20 on these same evaluation seeds. The earlier comparison with that rule and the globally coordinated reference is reported in Appendix~\ref{app:local-controller}. The coordinated reference led on absolute admission in that study, with both a larger information set and control of the joint action.

\subsection{RQ2: Structured and binary learner rewards}
\label{sec:rq2}

B2 and B3 use the same reward history to weight proposers. B2 trains on a binary finalization reward and B3 on the role-aware reward in Eq.~\eqref{eq:success-rewards}. At $n=5$, the paired success difference is $-0.094$ (CI $[-0.281,0.109]$, $p=0.381$). At $n=20$ it is $+0.094$ (CI $[0.003,0.198]$) but the exact test is $p=0.117$. Throughput follows the same uncertain pattern. Role-aware learner reward shaping therefore has no robust stationary advantage.

In the $n=20$ shift experiments, the complete reward schemes differ in retention. B3 retention exceeds B2 by 0.282 under S1 load shift ($p=0.0195$), 0.132 under S2 reception shift ($p=0.0098$), and 0.225 under S3 combined shift ($p=0.002$). Normalized AURC improves by 0.147, 0.086, and 0.145, respectively. These differences are not reliable at $n=5$. The design attributes these differences to the choice of reward scheme as a whole.

\subsection{RQ3: Continued updating after a reception change}
\label{sec:rq3}

For each learner and each of ten seeds at $n=20$, we trained once for 15 episodes at $p_{\mathrm{recv}}=.95$. Four branches then loaded the same environment and history, actor and critic parameters, optimizers, experience buffers and random state. Each branch ran a further 15 episodes. Reception either stayed at .95 or fell to .50, crossed with continuing or freezing all gradient updates. Frozen policies retained stochastic action sampling, 0.1 exploration probability and the common forcing rule. Transaction and broadcast draws matched across branches. The mechanism controller was disabled from the start and all four branches used $(R,P,I,\delta)=(25,1.5,12,.85)$. We checked checkpoint identity, unchanged weights and optimizer steps under freezing, and identical first submitted actions.

\begin{figure*}[!tp]
\centering
\includegraphics[width=.95\textwidth]{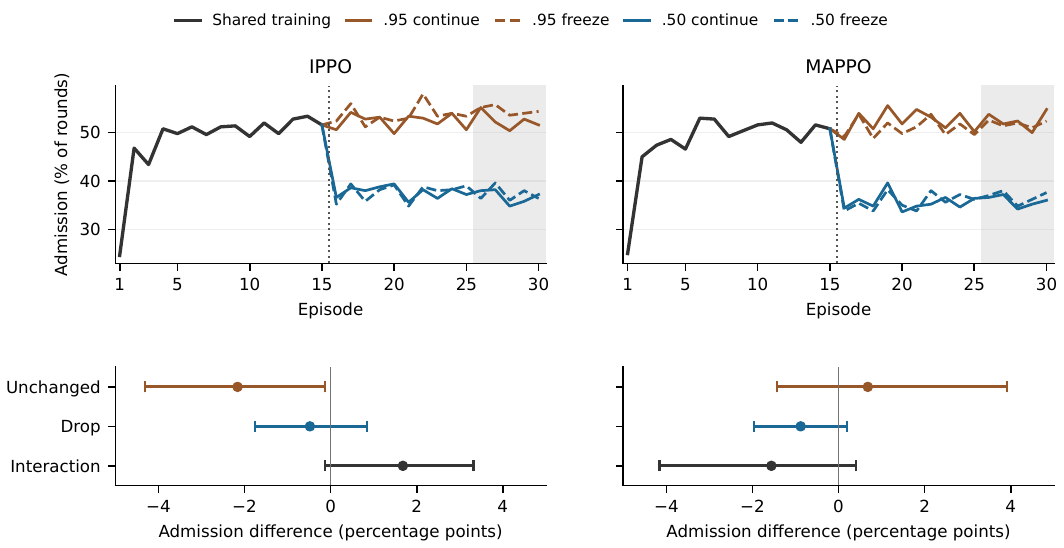}
\caption{Block admission before and after the shared checkpoint at 20 nodes. Lines give ten-seed means. The vertical divider marks the first treatment episode, and the shaded window marks episodes 26--30. The lower panels show within-seed continued-minus-frozen effects in that window at each reception probability and their difference (low minus unchanged), with pointwise 95\% paired bootstrap intervals.}
\label{fig:adaptation}
\end{figure*}

At low reception the late admission rates for continued and frozen IPPO were 36.8\% and 37.3\%. The paired difference was $-0.48$ percentage points (95\% CI $[-1.76,0.84]$). For MAPPO the rates were 35.8\% and 36.7\%, a difference of $-0.88$ points ($[-1.96,0.20]$). The unchanged-reception controls estimate how much further training affects admission in the absence of a shift. Subtracting that update effect from the corresponding low-reception effect gave $+1.68$ points for IPPO ($[-0.12,3.32]$, Holm $p=.2344$) and $-1.56$ for MAPPO ($[-4.16,0.40]$, Holm $p=.2734$). Neither learner showed an additional admission benefit from updating after the drop (Fig.~\ref{fig:adaptation}). Each degraded branch recorded zero recoveries among ten seeds. Recovery required three consecutive episodes at or above 90\% of the seed's mean admission in episodes 11--15, counted at the third episode and right-censored after episode 30.

\paragraph{Retention under other schedules.}
Earlier single- and repeated-shift studies compared whole policies. The 5-node reception shift illustrates the effect of the denominator: MAPPO retained 0.875 of its pre-shift success versus 0.632 for the coordinated reference, yet its absolute post-shift success was lower (0.452 versus 0.588). Across repeated changes in load, reception or both, each learner exceeded the reference on relative retention in five of six degradation transitions, while the reference led on absolute success in every segment. With the controller off in the repeated reception study, first/second degradation retention was .657/.649 for the reference, .688/.705 for IPPO and .817/.700 for MAPPO. These comparisons describe performance relative to each method's own starting level. Appendix~\ref{app:local-controller} gives the original segment means. Only the four-branch experiment holds the learned starting policy fixed while varying subsequent updates.

\subsection{Robustness checks: scale, reception profiles, and duration}
\label{sec:robustness}

\begin{figure*}[!tp]
\centering
\includegraphics[width=\textwidth]{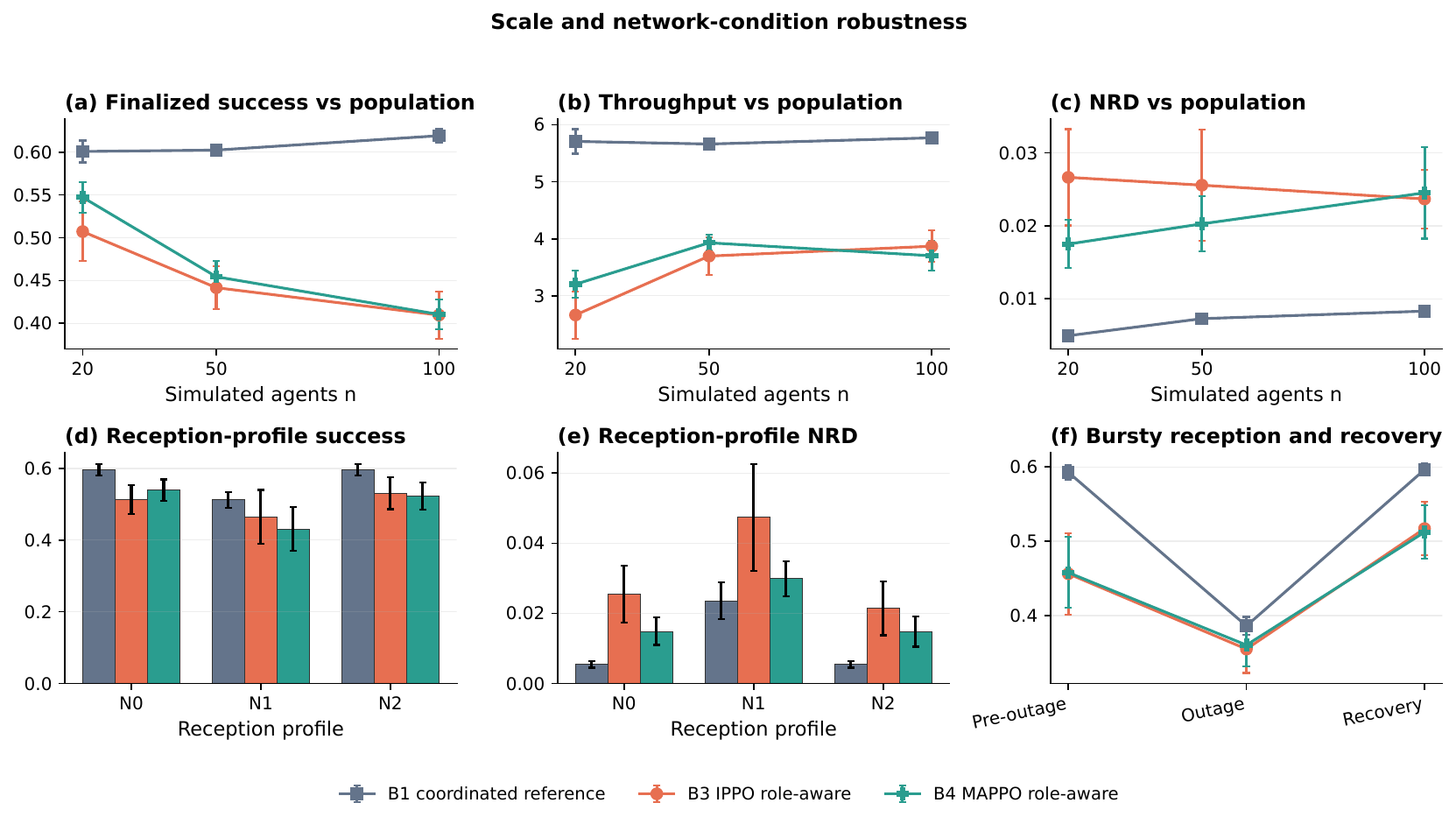}
\caption{Scale and network-condition robustness. The upper row compares finalized success, throughput, and NRD for $n\in\{20,50,100\}$ using five matched seeds. The lower row reports ten-seed outcomes under homogeneous-good (N0), heterogeneous-static (N1), and bursty (N2) reception and shows the N2 outage/recovery profile.}
\label{fig:robustness}
\end{figure*}

Fig.~\ref{fig:robustness} shows how the policies ranked as the simulated population grew. All runs up to 100 agents preserved canonical-chain continuity. Coordinated reference B1 success remains approximately $0.60$--$0.62$, whereas B3 declines from 0.507 at $n=20$ to 0.410 at $n=100$ and B4 from 0.547 to 0.410. The paired B4--B3 success difference is clear at $n=20$ ($+0.040$, CI $[0.017,0.062]$), uncertain at $n=50$ ($+0.013$, CI $[-0.016,0.038]$), and uncertain at $n=100$ ($+0.001$, CI $[-0.030,0.038]$). B4's NRD advantage follows the same pattern and is slightly reversed at $n=100$. All sizes received the same round budget while the centralized critic input grew with population.

At $n=20$, N1 assigns each node a seed-fixed reception probability sampled from $\{.95,.90,.80,.70,.60\}$; N2 uses ten episodes at $.95$, ten at $.50$, and ten after restoration to $.95$. Static heterogeneity lowers success and increases disagreement for all methods. The coordinated reference B1 maintains the highest admission rate. B4 retains lower NRD and tip disagreement than B3 under all three tested profiles, but its success advantage appears only in N0; mean B4 success is below B3 in N1 and N2. During the N2 outage, success changes from 0.59 to 0.39 for B1, 0.46 to 0.35 for B3, and 0.46 to 0.36 for B4, then returns to 0.60, 0.52, and 0.51.

Long-horizon runs at $n=20$ cover 200 episodes (10,000 rounds). The coordinated reference B1 remains stable, B3 success falls by 0.054 from episodes \mbox{1--30} to \mbox{151--200} (CI $[-0.080,-0.028]$), and B4 changes by $-0.016$ with an interval crossing zero while throughput and tip disagreement deteriorate modestly. Proposer Gini does not monotonically accumulate; learner-reward Gini increases by about 0.025 for both learned methods.

Mean wall time for a 30$\times$50 run at $n=100$ is 128 s for B1, 353 s for B3, and 260 s for B4 on the evaluation host; peak process memory is approximately 697, 1082, and 1085 MB. Full runtime, memory, secondary metrics, and long-horizon windows appear in Appendix~\ref{app:robustness-details}.

\subsection{RQ4: Coordination and fairness trade-offs}
\label{sec:rq4}

\paragraph{Integer thresholds.}
At $n=5$, raising $\tau$ from 2 to 4 increases finalized success from 0.403 to 0.652 and throughput from 0.718 to 1.213, but tip disagreement rises from 0.365 to 0.430 and stale-parent rejection from 0.102 to 0.266. At $n=20$, success peaks near the default $\tau=6$ (0.512), while tip disagreement rises monotonically from 0.129 at $\tau=4$ to 0.269 at $\tau=8$. A higher threshold admits more simultaneous proposal behavior: it may reduce congestion failure but increases speculative/stale work.

\begin{figure*}[!tp]
\centering
\includegraphics[width=\textwidth]{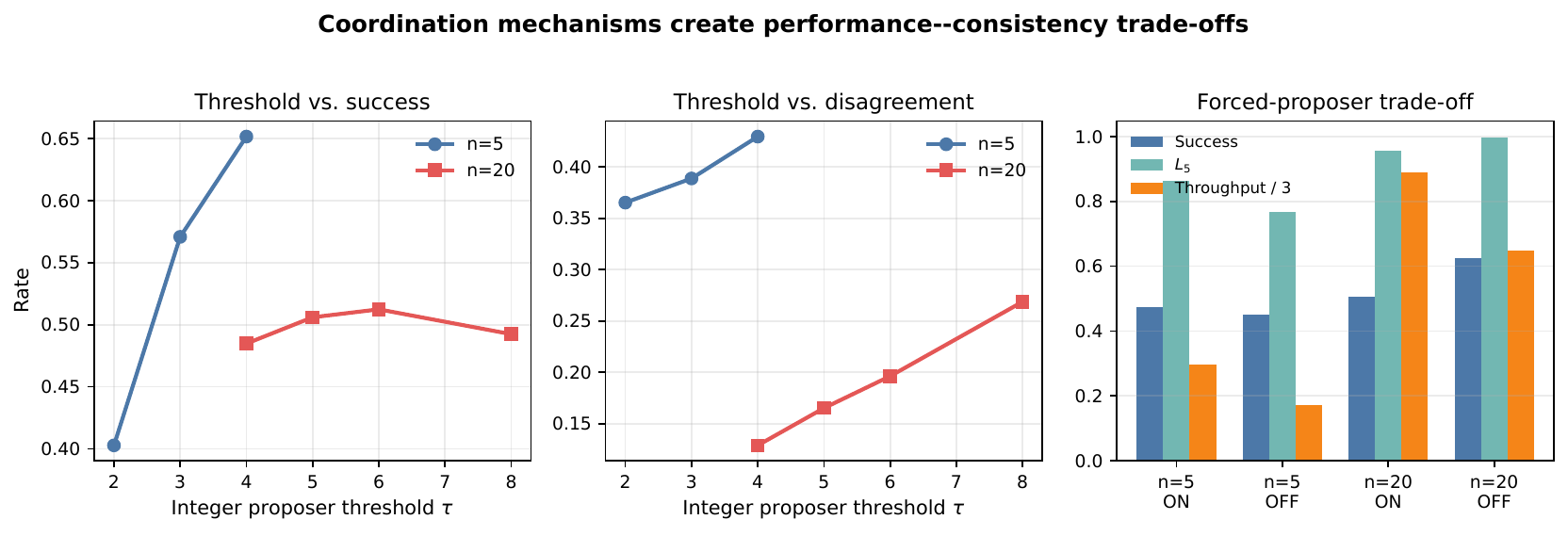}
\caption{Coordination and mechanism trade-offs. The first two panels show finalized success and replica behavior under direct integer-threshold changes; the third compares forced proposal ON and OFF. Throughput is divided by three only for visual alignment in the final panel and is reported without scaling in Table~\ref{tab:forced}.}
\label{fig:coordination-app}
\end{figure*}

Appendix Fig.~\ref{fig:coordination-app} compares thresholds and forced proposals. Table~\ref{tab:forced} gives the unscaled values.

\paragraph{Forced proposal.}
At $n=5$, forcing raises throughput and lowers proposer Gini (Table~\ref{tab:forced}), but estimates of success and $L_5$ are uncertain with five seeds. At $n=20$, forcing raises throughput by 0.715 while reducing success by 0.117 (CI $[-0.143,-0.090]$), reducing $L_5$ by 0.040, and raising stale-parent rejection by 0.133. About 54\% of selected forced attempts are rejected for stale parents.

\begin{table}[!tbp]
\centering
\caption{Forced proposal comparison (means over 5 matched seeds).}
\label{tab:forced}
\setlength{\tabcolsep}{3pt}
\begin{tabular}{@{}ccrrrr@{}}
\toprule
$n$ & Forced & Success & Throughput & $L_5$ & \shortstack[r]{Proposer\\Gini} \\
\midrule
5 & ON  & 0.474 & 0.890 & 0.864 & 0.551 \\
5 & OFF & 0.450 & 0.518 & 0.768 & 0.722 \\
20 & ON  & 0.507 & 2.664 & 0.957 & 0.193 \\
20 & OFF & 0.624 & 1.949 & 0.997 & 0.415 \\
\bottomrule
\end{tabular}
\end{table}

\paragraph{Proposer-history weighting.}
The capped ($w_{\max}=2$) and exponentially decayed ($0.95$ factor) histories do not measurably improve fairness over cumulative reward-history weighting in 30$\times$50 rounds. At $n=20$, proposer Gini is 0.186 with cumulative weighting, 0.193 with the cap, and 0.189 with decay; both paired confidence intervals relative to cumulative weighting include zero. At $n=5$, proposer Gini remains about 0.52 and the top-one share about 0.66 for all variants. At this population size the top-share statistic describes a single node. The comparison covers only the observed training horizon.

\subsection{RQ5: Attack-specific degradation and transaction conflicts}
\label{sec:rq5}

\begin{figure*}[!tp]
\centering
\includegraphics[width=\textwidth]{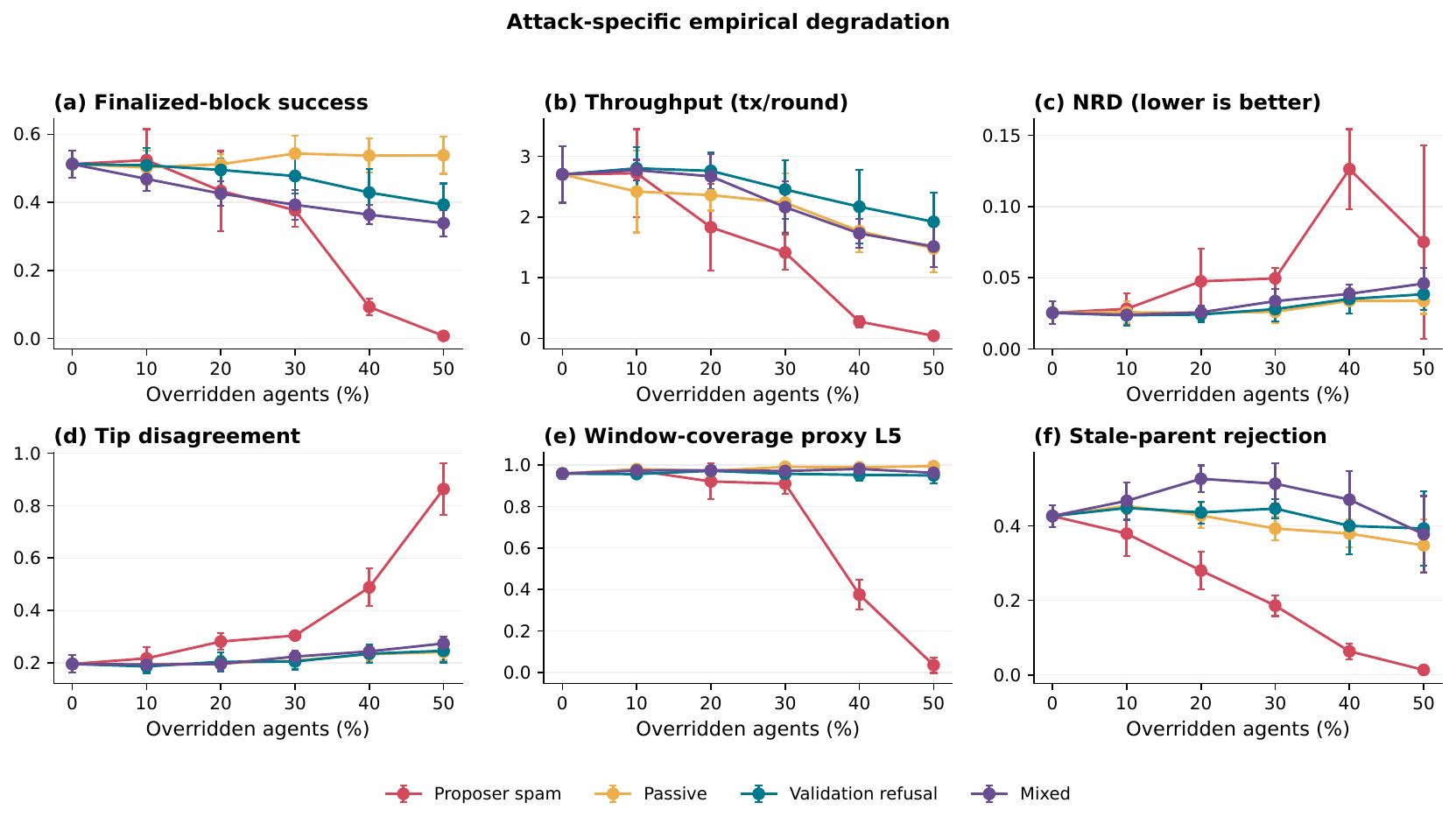}
\caption{Attack-specific empirical degradation at $n=20$. Each panel uses the same attacker-fraction axis to compare proposer spam, passive non-participation, validation refusal, and mixed action overrides across finalization, throughput, consistency, window coverage, and stale work. Ten seeds are used at 0\% and 30--50\%, and five at 10--20\%.}
\label{fig:adversarial}
\end{figure*}

Figure~\ref{fig:adversarial} compares four action overrides. Without overrides, success is 0.512 and $L_5=0.959$. We define a breakpoint as the smallest tested attacker fraction at which success falls to 80\% or less of the reference or $L_5$ falls by at least 0.10.

Spam crosses the breakpoint at 30\% and nearly stops finalization at 50\% (success 0.007, $L_5=0.035$). Its 30\% paired success effect is $-0.136$ (CI $[-0.177,-0.099]$, $p=0.002$). Mixed attacks also cross at 30\%, reaching success 0.339 at 50\%. Validation refusal degrades gradually and crosses at 50\% (success 0.393). Passive non-participation does not cross the rule through 50\%: success stays near 0.54 and $L_5$ near 0.99, while throughput falls from 2.702 to 1.481. Passive overrides replace every selected action with \emph{Wait}. Refusal overrides change only \emph{Validate} to \emph{Wait}, leaving proposals possible. The two interventions therefore change eligibility and reward histories in different ways.

The simulator has no operation for releasing a private chain. The four interventions measure the effect of overriding node actions under the common ledger admission rule.

Five transaction-conflict runs inject 25 pairs sharing $(\texttt{source\_id},\texttt{nonce})$ with different payloads. Repeated candidate encounters produce 33 detections and 33 rejections, with zero dual finalizations and zero canonical-continuity violations.

\section{Discussion}
\label{sec:discussion}

At 20 nodes, both learners produced blocks more frequently than the priority rule. The rule admitted fuller blocks, so it processed more transaction entries per round and left more replicas at the canonical tip. A mismatch at the end of a round can arise when a node misses a broadcast or extends its local chain after reception. Both outcomes are measured against the same canonical history.

At 5 nodes, MAPPO raised admission enough to offset its lower entries per block. Its replicas differed less over the full chain on average, even though their tips disagreed in more node-rounds. A design choice based on tip freshness can therefore differ from one based on the fraction of the chain that matches. The recorded entry counts include identical payloads that recur. Distinct user transactions completed per unit of wall time would require a different measurement.

A frozen policy still responds to changes in its local inputs. The branches with unchanged reception measure ordinary training progress, while the branches with degraded reception compare continued updates with frozen weights after the drop. For the tested checkpoints, the .95-to-.50 drop and the 15-episode horizon, the paired intervals in Section~\ref{sec:rq3} include zero. In the repeated-shift experiments a high retention ratio can coexist with a low absolute admission rate when a policy starts from a lower level.

A designated priority role gives the local rule a way to specialize without exchanging runtime messages. The globally coordinated reference jointly chooses actions using everyone's eligibility and inactivity. In the stationary comparison the controller follows the same rule for every local method, but can follow different realized parameter paths as actions change. The checkpoint experiment keeps those parameters fixed. The reward comparison varies the amount paid, the agents who receive it and the event that triggers payment together. It measures their combined effect on retention.

The model abstracts canonical admission as a shared operation and reduces communication to receipt of a broadcast. Nodes have no direct reception signal, topology observations or packet queues. The ledger gates enforce parent continuity and exclude conflicting payloads for the same source and nonce. These checks apply to one canonical sequence. Protocol-level finality and Byzantine fault tolerance would require explicit message exchange and quorum decisions. The scale and long-horizon studies describe the tested PPO implementations under their stated budgets.

\section{Conclusion}
\label{sec:conclusion}

Across ten matched seeds at each population size, IPPO and MAPPO produced more rounds with a canonical block than a locally executed rule selected on separate development seeds. The rule used a fixed priority node and required only local pool availability at execution. At 20 nodes, its less frequent blocks contained more entries, giving it higher throughput than either learner. Its replicas also matched the canonical tip more often. At 5 nodes MAPPO increased throughput and reduced whole-chain divergence relative to the rule, while tip disagreement rose.

With 20 nodes and the controller disabled, continuing to update either learner after reception fell from 0.95 to 0.50 yielded no detectable gain in late block admission over freezing its weights. All degraded branches remained below the prespecified recovery criterion over the 15-episode observation window. 

A designer choosing among these policies would favor different proposal behavior depending on whether the objective is frequent block admission, more entries processed per round, or better agreement with the canonical tip.

\section*{CRediT authorship contribution statement}
\noindent\textbf{Chen Song}\enspace Conceptualization, Methodology, Software, Formal analysis, Investigation, Writing -- original draft, Writing -- review \& editing, Visualization.\par
\noindent\textbf{Jing Li}\enspace Data curation, Investigation, Validation, Writing -- review \& editing.\par
\noindent\textbf{Tao Xie}\enspace Supervision, Validation, Writing -- review \& editing, Project administration.\par

\Needspace{7\baselineskip}
\section*{Declaration of competing interest}
The authors declare that they have no known competing financial interests or personal relationships that could have appeared to influence the work reported in this paper.

\Needspace{12\baselineskip}
\section*{Use of generative AI}
We used ChatGPT to polish the language and explore ways to present the results in text, tables, and figures. OpenAI Codex assisted with experimental design, simulator development, and data analysis. We reviewed and revised the AI-assisted material and take responsibility for the manuscript, analyses, and \mbox{reported findings.}

\section*{Funding}
This research received no external funding.

\section*{Data and code availability}
The code and experimental artifacts supporting the findings of this study will be made available in a public repository upon publication.

\Needspace{21\baselineskip}
\appendix
\section{Exploratory Components}
\label{app:exploratory}

We varied the mechanism controller, the encoding of node observations, and the source of transactions in separate experiments.

\subsection{Adaptive parameter controller}

The controller adjusts reward, penalty, inactivity, and decay parameters using throughput, divergence, and success feedback. The implementation retains the historical controller and two variants that use either proposer selection or block admission as the success signal. In the ON/OFF comparison, both treatments start with the same parameters. Turning the controller off keeps those values fixed. Relative retention persists with fixed parameters, and enabling the controller gives no consistent gain across methods. Section~\ref{sec:rq3} isolates the effect of further policy training.

\Needspace{28\baselineskip}
\subsection{Language-model observation augmentation}

The exploratory encoder converted the three numeric features and global context into text, embedded it with BERT, and concatenated the embedding with the actor input \cite{devlin_bert_2019}. Encoding these numeric inputs as text increased computational cost without a measurable consensus gain in the ablation. The configurations in Figs.~\ref{fig:consensus_loop} and \ref{fig:learning_framework} use the numeric inputs directly.

\subsection{Token-economy module}

The token module generated transfers for node pools. Fuller pools increased the number of entries per block and reduced empty-pool events. The primary comparisons control transaction arrivals directly.

\section{Secondary Metric Notes}

{\raggedright The analysis uses four fields for admission and replica behavior: \mbox{\nolinkurl{finalized_block_success_rate}}, \mbox{\nolinkurl{normalized_replica_divergence}}, \mbox{\nolinkurl{tip_disagreement_prevalence}}, and \mbox{\nolinkurl{fork_onset_round_rate}}. Mechanism success records whether selection reached a proposer. The additional field \mbox{\nolinkurl{divergent_branch_onsets_per_round}} counts each new branch and can exceed one when several branches begin in the same round.\par}

\onecolumn
\section{Information-Matched and Controller Details}
\label{app:local-controller}

The earlier symmetric-rule experiment uses ten matched seeds (0--9), 30 episodes, and 50 rounds per episode. Table~\ref{tab:local-paired-full} reports learned-minus-H\_local-rand paired effects. H\_local-rand's RNG seed is derived separately from the environment seed, and its nodes decide independently using Eq.~\eqref{eq:h-local}. These runs used eligibility-aware proposer selection and canonical-parent validation, with zero canonical-continuity violations. Their throughput statistic averages within-episode cumulative entry rates as defined in Section~\ref{sec:metrics}.

\begin{table}[H]
\centering
\caption{Information-matched local-baseline paired effects. Differences are learned minus H\_local-rand; CIs are paired 10,000-resample bootstrap intervals and $p$ is the exact sign-flip test.}
\label{tab:local-paired-full}
\setlength{\tabcolsep}{4pt}
\renewcommand{\arraystretch}{1.13}
\begin{tabular}{cclrrrr}
\toprule
$n$ & Contrast & Metric & Mean diff. & 95\% CI & $d_z$ & $p$ \\
\midrule
5 & B3--H & Finalized success & .187 & [.066,.296] & .96 & .0215 \\
5 & B3--H & Throughput & $-.378$ & [$-.627,-.107$] & $-.84$ & .0293 \\
5 & B3--H & NRD & .016 & [.005,.027] & .84 & .0273 \\
5 & B3--H & Tip disagreement & .206 & [.096,.356] & .92 & .0020 \\
5 & B3--H & Fork-onset rate & .222 & [.080,.332] & 1.04 & .0137 \\
5 & B3--H & Stale rejection & $-.087$ & [$-.105,-.068$] & $-2.81$ & .0020 \\
5 & B4--H & Finalized success & .322 & [.219,.404] & 2.04 & .0039 \\
5 & B4--H & Throughput & .142 & [$-.013,.335$] & .48 & .1914 \\
5 & B4--H & NRD & $-.012$ & [$-.018,-.006$] & $-1.21$ & .0059 \\
5 & B4--H & Tip disagreement & .029 & [$-.008,.059$] & .52 & .1289 \\
5 & B4--H & Fork-onset rate & .160 & [.030,.262] & .81 & .0449 \\
5 & B4--H & Stale rejection & $-.096$ & [$-.106,-.086$] & $-5.39$ & .0020 \\
\midrule
20 & B3--H & Finalized success & .137 & [.110,.163] & 3.09 & .0020 \\
20 & B3--H & Throughput & $-.571$ & [$-.850,-.323$] & $-1.25$ & .0020 \\
20 & B3--H & NRD & .015 & [.011,.020] & 2.04 & .0020 \\
20 & B3--H & Tip disagreement & .114 & [.096,.133] & 3.57 & .0020 \\
20 & B3--H & Fork-onset rate & .299 & [.286,.311] & 13.84 & .0020 \\
20 & B3--H & Stale rejection & .028 & [.004,.048] & .75 & .0449 \\
20 & B4--H & Finalized success & .164 & [.146,.182] & 5.21 & .0020 \\
20 & B4--H & Throughput & $-.054$ & [$-.233,.127$] & $-.17$ & .5938 \\
20 & B4--H & NRD & .005 & [.002,.007] & 1.16 & .0078 \\
20 & B4--H & Tip disagreement & .062 & [.045,.082] & 1.97 & .0020 \\
20 & B4--H & Fork-onset rate & .243 & [.208,.276] & 4.14 & .0020 \\
20 & B4--H & Stale rejection & .010 & [$-.013,.036$] & .25 & .4902 \\
\bottomrule
\end{tabular}
\end{table}

The controller comparison uses ten matched seeds at $n=20$ and reception schedule $.95\to.50\to.95\to.50$, with four 15-episode segments. Both treatments begin from $(R,P,I,\delta)=(25,1.5,12,.85)$. OFF records zero updates and remains exactly constant; ON updates once per five lifetime steps (600 times per run). Table~\ref{tab:controller-segments-full} lists the segment means, and Table~\ref{tab:controller-traces} gives the update counts and final parameter ranges.

\begin{table}[H]
\centering
\caption{Controller ON/OFF comparison: ten-seed mean metrics by 15-episode segment. B1 is the coordinated reference.}
\label{tab:controller-segments-full}
\setlength{\tabcolsep}{4pt}
\begin{tabular}{llrrrrr}
\toprule
Condition & Segment & Success & Throughput & NRD & Tip disagree. & Stale reject. \\
\midrule
B1-OFF & Good 1 & .593 & 5.659 & .006 & .067 & .387 \\
B1-OFF & Poor 1 & .392 & 3.669 & .064 & .301 & .588 \\
B1-OFF & Good 2 & .597 & 5.645 & .006 & .067 & .383 \\
B1-OFF & Poor 2 & .391 & 3.639 & .066 & .306 & .589 \\
B1-ON & Good 1 & .593 & 5.659 & .006 & .067 & .387 \\
B1-ON & Poor 1 & .392 & 3.669 & .064 & .301 & .588 \\
B1-ON & Good 2 & .597 & 5.645 & .006 & .067 & .383 \\
B1-ON & Poor 2 & .391 & 3.639 & .066 & .306 & .589 \\
\midrule
B3-OFF & Good 1 & .491 & 2.863 & .023 & .169 & .431 \\
B3-OFF & Poor 1 & .365 & 2.102 & .083 & .384 & .577 \\
B3-OFF & Good 2 & .515 & 3.113 & .018 & .147 & .422 \\
B3-OFF & Poor 2 & .363 & 2.133 & .082 & .386 & .579 \\
B3-ON & Good 1 & .476 & 2.698 & .025 & .187 & .427 \\
B3-ON & Poor 1 & .358 & 1.918 & .089 & .406 & .593 \\
B3-ON & Good 2 & .489 & 2.669 & .024 & .181 & .448 \\
B3-ON & Poor 2 & .357 & 1.995 & .092 & .408 & .587 \\
\midrule
B4-OFF & Good 1 & .439 & 3.049 & .019 & .126 & .387 \\
B4-OFF & Poor 1 & .363 & 2.331 & .076 & .369 & .547 \\
B4-OFF & Good 2 & .493 & 3.226 & .014 & .128 & .402 \\
B4-OFF & Poor 2 & .356 & 2.300 & .076 & .366 & .560 \\
B4-ON & Good 1 & .469 & 3.187 & .018 & .123 & .385 \\
B4-ON & Poor 1 & .348 & 2.334 & .073 & .348 & .535 \\
B4-ON & Good 2 & .498 & 3.283 & .013 & .124 & .406 \\
B4-ON & Poor 2 & .355 & 2.305 & .074 & .360 & .559 \\
\bottomrule
\end{tabular}
\end{table}

With OFF, first/second degradation retention is .657/.649 for B1, .688/.705 for B3, and .817/.700 for B4. The first B4--B1 effect is $+.160$ (CI $[.070,.244]$, $p=.0117$); second-degradation effects are $+.056$ for B3--B1 (CI $[.015,.097]$) and $+.050$ for B4--B1 (CI $[.012,.095]$). B1 remains highest in absolute success in every segment.

\begin{table}[H]
\centering
\caption{Controller trajectory verification. Every ON run has 600 updates; every OFF run has zero. Ranges are final values over ten seeds.}
\label{tab:controller-traces}
\begin{tabular}{lrrrrr}
\toprule
Condition & Updates & Final $R$ & Final $P$ & Final $I$ & Final $\delta$ \\
\midrule
B1-OFF/B3-OFF/B4-OFF & 0 & 25 & 1.5 & 12 & .85 \\
B1-ON & 600 & 200 & 1.500--1.665 & 12 & .85 \\
B3-ON & 600 & 200 & 2.024--3.000 & 7--12 & .600--.756 \\
B4-ON & 600 & 200 & 1.531--1.801 & 7--11.584 & .600--.759 \\
\bottomrule
\end{tabular}
\end{table}

\begin{figure}[H]
\centering
\includegraphics[width=\textwidth]{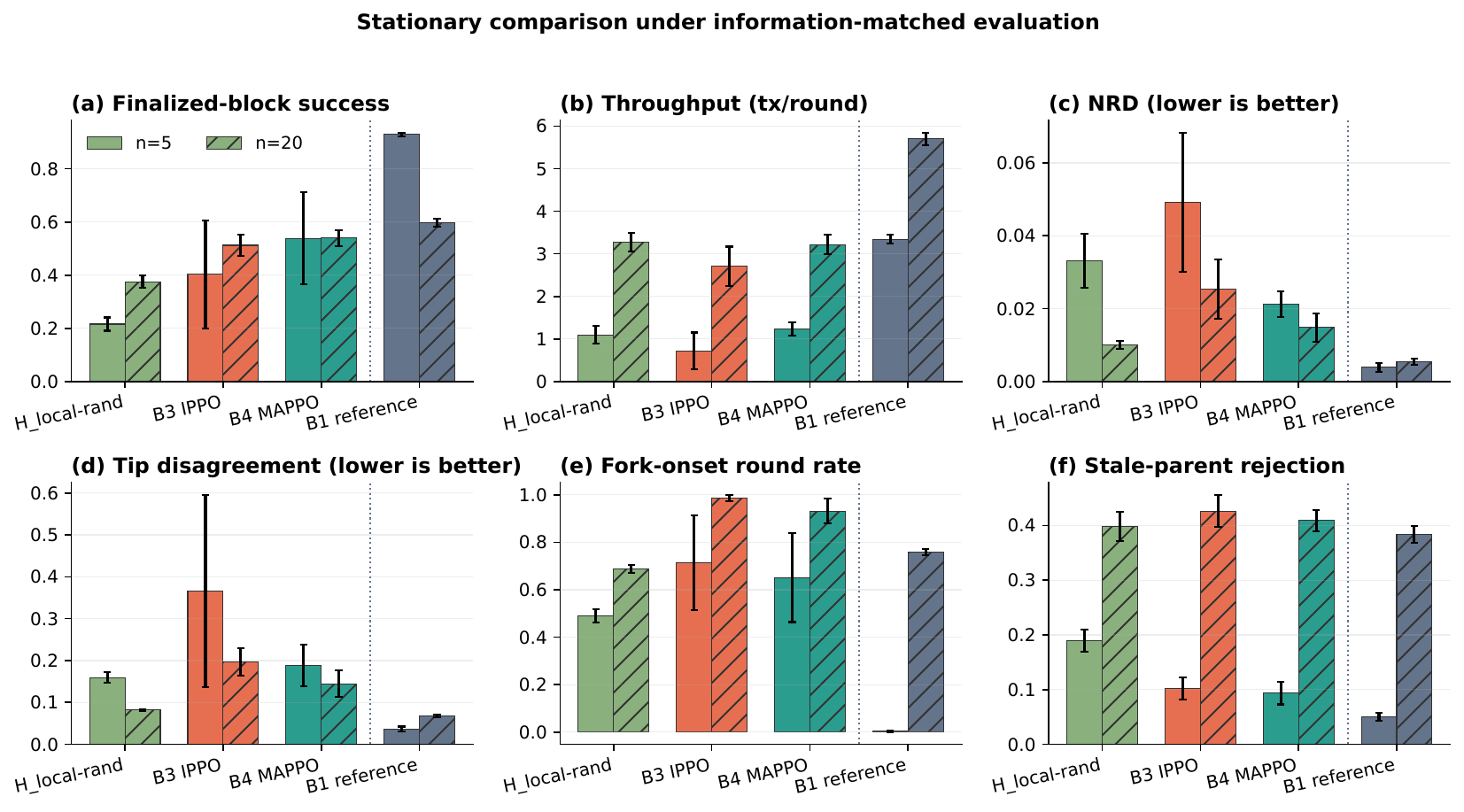}
\caption{Stationary comparison using the symmetric local rule. The dotted divider separates the globally coordinated scheduler from the local policies. Throughput uses the within-episode cumulative-rate average. Bars summarize the final five episodes over ten seeds.}
\label{fig:symmetric-app}
\end{figure}

\begin{figure}[H]
\centering
\includegraphics[width=\textwidth]{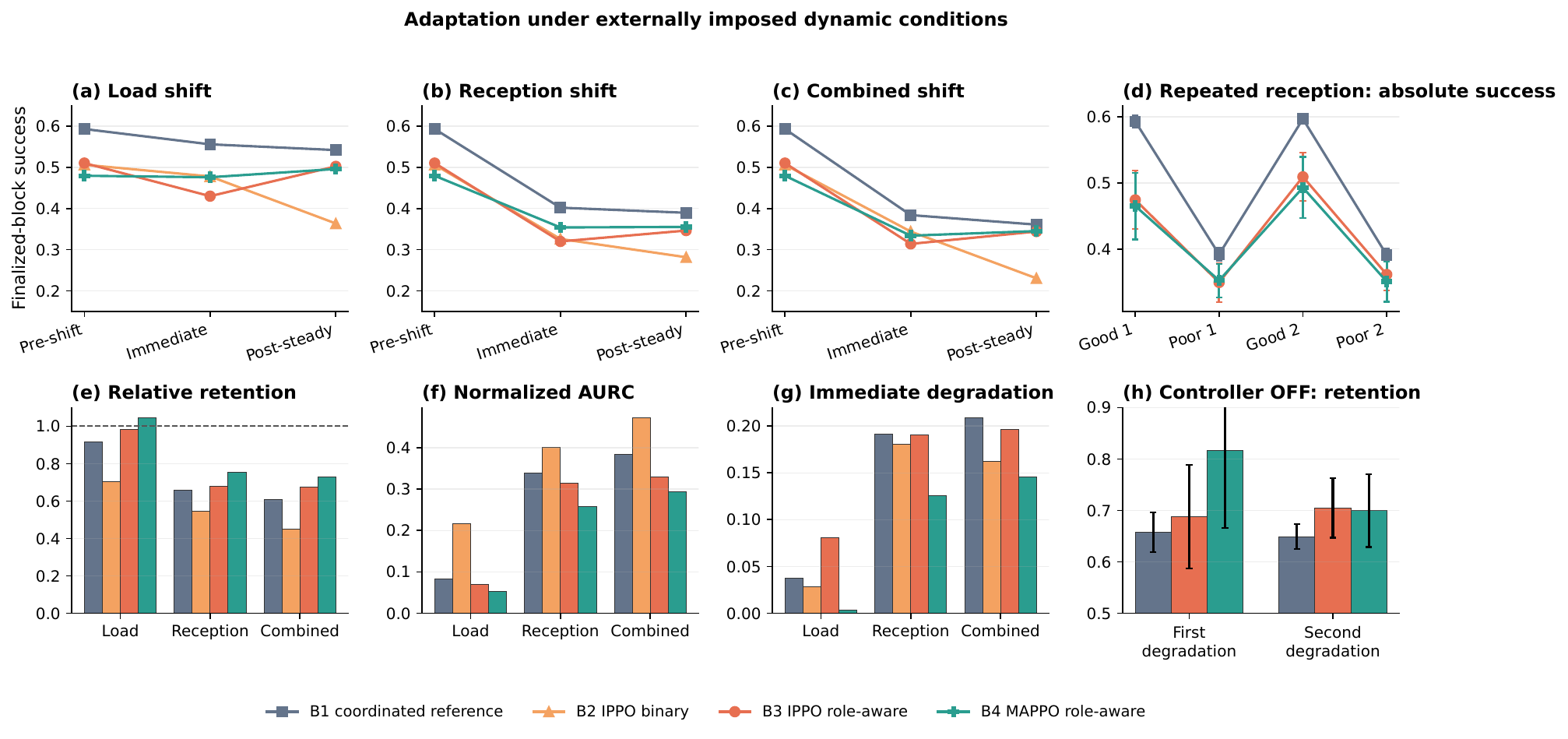}
\caption{Single and repeated shifts at 20 nodes. The upper panels give absolute admission rates. The lower panels report retention, recovery shortfall, immediate degradation and controller-off repeated reception. Figure~\ref{fig:adaptation} gives the separate same-checkpoint comparison.}
\label{fig:shift-app}
\end{figure}

\paragraph{Stationary and shift comparisons with the symmetric local rule and coordinated reference.}
Figure~\ref{fig:symmetric-app} compares the learning methods with the symmetric rule and the separately evaluated global scheduler. Figure~\ref{fig:shift-app} shows absolute and relative performance for the single and repeated shift schedules. Under the combined shift, for example, MAPPO's retention exceeded that of the coordinated reference by .224 at five nodes and .120 at twenty. At five nodes under the reception shift, MAPPO's retention exceeded IPPO's by .239 (95\% CI $[.085,.387]$). Both policies continued to train in those comparisons.

\clearpage
\section{Scale, Network, and Duration Details}

\label{app:robustness-details}

These experiments use eligibility-aware proposer selection and a shared controller with mechanism-success feedback. Each run records its configuration and metric definitions.

\subsection{Scale-robustness details}

\begin{figure}[H]
\centering
\includegraphics[width=.87\textwidth]{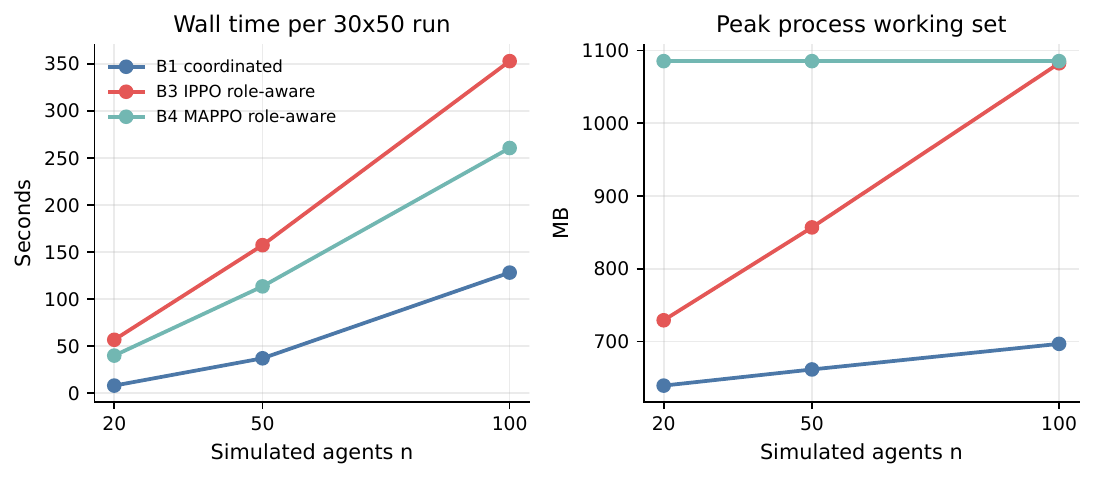}
\caption{Empirical wall-time and process-memory measurements. Wall time and memory are measured at three population sizes.}
\label{fig:runtime-app}
\end{figure}

Tables~\ref{tab:scale-full} and \ref{tab:runtime-full} report the full scale and implementation-cost summaries; Fig.~\ref{fig:runtime-app} shows the empirical cost trend.

\begin{table}[H]
\centering
\caption{Scale-robustness results (five matched seeds; mean values, with success SD in parentheses).}
\label{tab:scale-full}
\setlength{\tabcolsep}{3.6pt}
\begin{tabular}{@{}crrrrrrr@{}}
\toprule
Method/$n$ & Success & Throughput & NRD & Tip disagree. & Stale reject. & Proposer Gini & Learner-reward Gini \\
\midrule
B1/20  & .601 (.013) & 5.707 & .0050 & .0663 & .379 & .004 & .000 \\
B3/20  & .507 (.035) & 2.664 & .0266 & .2013 & .438 & .193 & .090 \\
B4/20  & .547 (.018) & 3.203 & .0175 & .1660 & .419 & .210 & .093 \\
B1/50  & .602 (.005) & 5.661 & .0073 & .0725 & .394 & .541 & .012 \\
B3/50  & .442 (.025) & 3.697 & .0256 & .2064 & .540 & .151 & .082 \\
B4/50  & .454 (.018) & 3.930 & .0203 & .1863 & .545 & .132 & .071 \\
B1/100 & .619 (.008) & 5.769 & .0083 & .0769 & .378 & .766 & .009 \\
B3/100 & .410 (.028) & 3.869 & .0237 & .1877 & .590 & .233 & .081 \\
B4/100 & .410 (.018) & 3.702 & .0245 & .2114 & .585 & .236 & .078 \\
\bottomrule
\end{tabular}
\end{table}

\begin{table}[H]
\centering
\caption{Measured implementation cost per 30$\times$50 run. Component times and peak RSS are means over five seeds.}
\label{tab:runtime-full}
\begin{tabular}{@{}crrrrrr@{}}
\toprule
Method/$n$ & Wall (s) & Action/inference (s) & Environment (s) & Learner (s) & Peak RSS (MB) & CPU util. (\%) \\
\midrule
B1/20  & 8.1   & 3.0  & 1.7 & 3.1   & 639  & 6.2 \\
B1/50  & 37.1  & 16.3 & 3.7 & 16.7  & 662  & 6.1 \\
B1/100 & 128.1 & 59.7 & 6.7 & 61.1  & 697  & 6.2 \\
B3/20  & 56.8  & 6.6  & 1.7 & 48.3  & 729  & 49.5 \\
B3/50  & 157.3 & 24.1 & 3.8 & 129.1 & 857  & 49.5 \\
B3/100 & 352.8 & 66.6 & 6.5 & 279.2 & 1082 & 43.0 \\
B4/20  & 40.0  & 6.7  & 1.8 & 31.3  & 1085 & 49.5 \\
B4/50  & 113.5 & 24.5 & 3.9 & 84.7  & 1085 & 49.4 \\
B4/100 & 260.5 & 66.2 & 6.4 & 187.2 & 1085 & 39.3 \\
\bottomrule
\end{tabular}
\end{table}

\clearpage
\subsection{Reception-profile details}

Table~\ref{tab:network-full} reports the three profiles. Table~\ref{tab:n1-seeds} gives the number of nodes assigned to each N1 reception level. Each seed uses the identical ordered node-level vector across B1/B3/B4; the manifests retain those vectors.

\renewcommand{\arraystretch}{1.24}
\begin{table}[H]
\centering
\caption{Reception-profile results at $n=20$ (ten matched seeds; mean values, with success SD in parentheses).}
\label{tab:network-full}
\begin{tabular}{clrrrrrr}
\toprule
Profile & Method & Success & Throughput & NRD & Tip disagree. & Stale reject. & Proposer Gini \\
\midrule
N0 & B1 & .597 (.016) & 5.699 & .0054 & .0671 & .383 & .005 \\
N0 & B3 & .512 (.041) & 2.702 & .0254 & .1962 & .426 & .186 \\
N0 & B4 & .540 (.030) & 3.219 & .0149 & .1443 & .409 & .190 \\
N1 & B1 & .512 (.022) & 4.868 & .0236 & .1602 & .468 & .005 \\
N1 & B3 & .465 (.075) & 2.435 & .0474 & .2849 & .469 & .199 \\
N1 & B4 & .431 (.060) & 2.870 & .0299 & .2019 & .459 & .185 \\
N2 & B1 & .597 (.016) & 5.699 & .0054 & .0671 & .383 & .005 \\
N2 & B3 & .530 (.044) & 2.933 & .0214 & .1716 & .429 & .195 \\
N2 & B4 & .523 (.039) & 3.267 & .0148 & .1475 & .424 & .176 \\
\bottomrule
\end{tabular}
\end{table}

\begin{table}[H]
\centering
\caption{N1 node counts by reception level.}
\label{tab:n1-seeds}
\setlength{\tabcolsep}{3pt}
\begin{tabular}{crrrrr}
\toprule
Seed & .95 & .90 & .80 & .70 & .60 \\
\midrule
0 & 4 & 2 & 4 & 5 & 5 \\
1 & 4 & 4 & 5 & 2 & 5 \\
2 & 4 & 5 & 3 & 3 & 5 \\
3 & 8 & 3 & 3 & 3 & 3 \\
4 & 2 & 3 & 4 & 4 & 7 \\
5 & 7 & 3 & 4 & 2 & 4 \\
6 & 2 & 4 & 6 & 6 & 2 \\
7 & 4 & 3 & 3 & 4 & 6 \\
8 & 4 & 6 & 4 & 4 & 2 \\
9 & 3 & 1 & 2 & 7 & 7 \\
\bottomrule
\end{tabular}
\end{table}

\clearpage
\subsection{Long-horizon and repeated-shift details}

\begin{figure}[H]
\centering
\includegraphics[width=\textwidth]{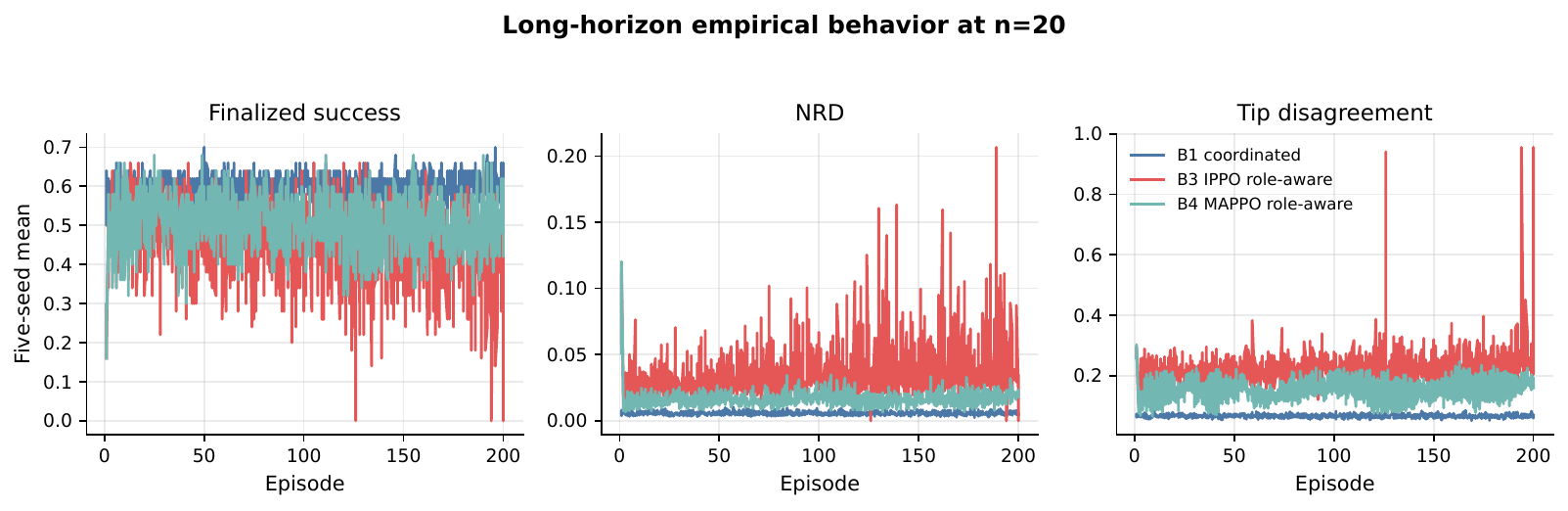}
\caption{Five-seed mean trajectories over 200 episodes. IPPO admission declines over the run. MAPPO shows a smaller change in admission and some deterioration in throughput and tip agreement.}
\label{fig:long-app}
\end{figure}

The paired steady-retention interval favors B3 over B1 in five of six degradation transitions and B4 over B1 in five of six. Every B4--B3 steady-retention interval crosses zero. Table~\ref{tab:long-full} and Fig.~\ref{fig:long-app} report the long-horizon windows and trajectories, while Table~\ref{tab:repeat-full} summarizes the repeated-shift segments. The run records also include paired effects, immediate response, recovery fraction, normalized AURC, and secondary replica metrics.

\renewcommand{\arraystretch}{1.12}
\begin{table}[H]
\centering
\caption{Long-horizon windows at $n=20$ (five-seed means). Each cell is finalized success / throughput.}
\label{tab:long-full}
\begin{tabular}{lccc}
\toprule
Episodes & B1 coordinated & B3 IPPO role-aware & B4 MAPPO role-aware \\
\midrule
1--30    & .595 / 5.640 & .485 / 2.557 & .507 / 3.124 \\
31--60   & .594 / 5.625 & .486 / 2.465 & .516 / 3.134 \\
61--100  & .597 / 5.662 & .462 / 2.203 & .512 / 3.103 \\
101--150 & .594 / 5.668 & .456 / 2.177 & .501 / 3.064 \\
151--200 & .596 / 5.647 & .431 / 1.993 & .491 / 2.934 \\
\bottomrule
\end{tabular}
\end{table}

\begin{table}[H]
\centering
\caption{Repeated shifts at $n=20$ (ten-seed mean finalized success by 15-episode segment).}
\label{tab:repeat-full}
\begin{tabular}{clrrrr}
\toprule
Shift & Method & Segment 1 & Segment 2 & Segment 3 & Segment 4 \\
\midrule
Load & B1/B3/B4 & .59/.47/.47 & .54/.49/.49 & .59/.51/.50 & .54/.49/.47 \\
Reception & B1/B3/B4 & .59/.47/.47 & .39/.35/.35 & .60/.51/.49 & .39/.36/.35 \\
Combined & B1/B3/B4 & .59/.47/.47 & .36/.34/.34 & .59/.52/.50 & .36/.34/.34 \\
\bottomrule
\end{tabular}
\end{table}

\clearpage
\twocolumn

\renewcommand{\bibfont}{\normalsize\raggedright}
\interlinepenalty=10000

\end{document}